\documentclass[11pt]{article}

\usepackage[margin=1in]{geometry}
\usepackage{amsmath}
\usepackage{amssymb}
\usepackage{graphicx}
\usepackage{booktabs}
\usepackage[numbers,sort&compress]{natbib}
\usepackage{caption}
\usepackage{hyperref}
\hypersetup{hidelinks}

\usepackage{authblk}

\title{
Predicting when hybrid quantum models fail on hardware: a case study on quantum PDE solvers
}

\author[a]{Pranav Nagendra Bykampadi\thanks{\texttt{pbykamp@umd.edu}}}
\author[a,b]{Shabnam Jabeen\thanks{\texttt{jabeen@umd.edu}}}

\affil[a]{Department of Physics, University of Maryland, College Park, MD 20742, U.S.A.}
\affil[b]{National Quantum Lab, University of Maryland, College Park, MD 20742, U.S.A.}

\date{\today}

\begin{document}
\maketitle

\begin{abstract}
Hybrid quantum machine-learning models pass the measured outputs of a small quantum circuit to a classical network. Such models are almost always developed on noiseless simulators, but real quantum computers return noisy measurements, so a model that does well in simulation can fail on hardware. We show that this failure can be anticipated before any hardware is used, using a single number  quickly computable on a laptop: the gain, which measures how strongly the classical readout magnifies errors in the circuit’s measurements. A first-order error-propagation argument bounds the error that hardware adds to any such model by the gain times the measurement error, independent of the task. We test this on quantum physics-informed neural networks (QPINNs), which solve differential equations and allow exact error measurement. Across 61 evaluations of 22 trained models on four backends, including the real IonQ Forte and IBM Marrakesh quantum processors, hardware error follows the gain as a power law, $\mathrm{err} \approx
19\,G^{0.45}$, with $R^2 = 0.86$, while accuracy in noiseless simulation does not: a model with 0.84\% simulated error but gain 36 returned 93–97\% error on both machines, while one with 1.70\% simulated error and gain 3.7 returned 33–38\%. Encodings that let the input reach the circuit flexibly produce low-gain models that transfer to hardware. The fitted constants are specific to our protocol, and testing the relation on other hybrid architectures and tasks is the natural next step. We make no claim of quantum advantage. Our claim is narrower but practical: before paying for quantum hardware, measure the gain.

\end{abstract}

\section{Introduction}
\label{sec:intro}

Physics-informed neural networks (PINNs) are a way of solving differential
equations with neural networks \citep{raissi2019pinn}. Instead of training the
network on examples of the correct answer, a PINN is trained so that its output
satisfies the equation itself. A quantum PINN takes this idea and replaces part
of the network with a small quantum circuit \citep{markidis2022qpinngpu,
berger2025trainable, farea2025qcpinn}. The motivation is that a quantum circuit
might be able to represent useful structure using fewer parameters than a
classical network, and that this could become important on future hardware.

However, almost all of this work has been done on simulators. A simulator runs
the quantum circuit exactly, with no noise, on a regular computer. Real quantum
computers are different. Their gates are imperfect, and every measurement is
only a statistical estimate based on a finite number of repeated runs. This
means that a model trained on a simulator will see slightly different numbers
once it is moved onto a real machine. Some models handle this change well and
some do not, and until now the only way to find out which is which was to
actually run the model on hardware, which costs both money and time.

The goal of this paper is to predict how a model will do on hardware before
running it there. The main idea is fairly simple. In a quantum PINN, the
measurements from the circuit are passed into a small classical neural network,
which we call the postprocessor. If this network is steep, meaning that a small
change in its input leads to a large change in its output, then the small
measurement errors from the hardware turn into large errors in the final
answer. If the network is not steep, those errors stay small. We measure this
steepness, which we call the gain, and show that it predicts the error a model
will have on hardware.

We test this idea using three different ways of feeding the input coordinates
into the circuit, on a family of Helmholtz equations, using two noisy
simulators and two real quantum computers that are built on different physical
technologies. In every case, the gain predicts the hardware error. It also
works in cases where the most obvious alternative, the model's accuracy on the
simulator, does not.

\subsection{Background and terminology}
\label{sec:terms}

The rest of this paper relies on a few ideas from machine learning and
numerical analysis. We define them here in simple terms, since most of the
misunderstandings we ran into while working on this project came from these
terms.

\paragraph{Training loss vs.\ test error.}
During training, the optimizer tries to push down a quantity called the
training loss. For a PINN, the training loss measures how badly the network
violates the equation at a fixed set of training points, and it is the only
thing the optimizer can see. The test error is something different: it
measures how far the network's answer is from the true answer, evaluated on a
fine grid of points that the network never trained on. This is the quantity we
actually care about, but the optimizer never sees it. Usually the two go down
together, but this is not guaranteed, and Figure~\ref{fig:curves} shows an
example where they do not.

\paragraph{Relative $L_2$ error.}
This is the test error we use throughout the paper. To compute it, we take the
network's answer and the true answer at every point on a grid and subtract one
from the other at each point. We then square each of these differences, add
them all up, and take the square root, which gives the overall size of the
mistake. We do the same thing with the true answer by itself, which gives the
overall size of the answer. Finally, we divide the first quantity by the second
and multiply by 100. Written as a formula,
\begin{equation*}
    \mathrm{err} = 100 \times \frac{\|\hat u - u\|_2}{\|u\|_2},
\end{equation*}
where $\hat u$ is the network's answer and $u$ is the true answer on the grid.
The name ``$L_2$'' refers to this square-add-square-root operation, which is
the same operation that gives the straight-line length of a vector. Dividing by
the size of the true answer makes the error relative, so an error of 10\% means
the same thing whether the answer's values are near 1 or near 1000. Two
consequences of this definition are worth pointing out. First, since the
differences are squared, a few points that are badly wrong will dominate many
points that are only slightly wrong. Second, an error of exactly 100\% is what
you get by simply answering zero everywhere, because then the mistake is the
whole answer. So anything at or above 100\% should not be considered a
solution.

\paragraph{Correlation.}
Along with the error, we also report the Pearson correlation between the
predicted and true answers over the same grid. This measures something
different, namely whether the predicted pattern has the right shape.
Correlation ignores the overall scale, so a prediction that is exactly the true
answer shrunk by half would have a correlation of 1 but an error of 50\%. We
report both numbers because a model on noisy hardware usually keeps the right
shape but loses some of the scale, and looking at only one of the two numbers
would hide this.

\paragraph{Loss curves and overfitting.}
A loss curve plots the training loss over the course of training. In our
figures we also plot the test error on the same figure, using a second axis,
since the two quantities have different units and very different ranges. In a
healthy training run, both curves go down together. The unhealthy pattern is
when the training loss keeps going down while the test error starts going up.
This is called overfitting, and it means the network has found a way to
satisfy the equation at its training points that is wrong everywhere else. This
can easily happen with a PINN when the model has more parameters than there are
training points, because satisfying an equation at only a handful of points
does not determine what the solution looks like in between them.

\paragraph{Seeds.}
Training starts from random initial values, and the starting value of the
random number generator is called the seed. Two runs with the same seed and
the same settings give identical results, while runs with different seeds are
independent attempts that can end up in different places. For every matched
comparison, we report results for three seeds (42, 43, and 44) and give the
mean and standard deviation across them.

\paragraph{Shots.}
A quantum computer does not directly return a number. Instead, each qubit
returns one of two outcomes at random when it is measured, with probabilities
set by the circuit. To estimate the average value, the circuit has to be run
many times, and each of these runs is called a shot. We use 512 shots per
circuit, which means each measured value has an uncertainty of roughly
$\pm 0.04$.

\paragraph{Clean vs.\ hardware-style evaluation.}
Clean evaluation uses a perfect (noiseless) simulator on a dense $100\times100$
grid. Hardware-style evaluation uses 16 points with 512 shots per point, run
either on a simulator that imitates a real machine's noise or on the real
machine itself. Every hardware number in this paper uses the same
hardware-style protocol, so they can be compared directly.

\paragraph{Gain.}
The steepness of the postprocessor, measured at the points the circuit actually
lands on. Section~\ref{sec:gain} explains exactly how it is computed.

\section{Related Work}
\label{sec:related}

Quantum PINNs have been applied to fluid problems \citep{sedykh2024cfd,
xiao2025hqpinn}, transport equations \citep{siegl2025transport},
reaction-diffusion systems \citep{tran2026xte}, the lid-driven cavity
\citep{nogueira2026qpinn}, integro-differential equations
\citep{gupta2026integro}, and several standard benchmarks
\citep{farea2025qcpinn, zabihi2026hybrid}. However, all of these works evaluate
their models on simulators.

Separately, there is a growing body of work that studies how noise affects
hybrid quantum-classical networks \citep{wang2025noisyhqnn,
russo2026hqnnrobust, bose2026noise}, tests error-mitigation methods on
PDE-related circuits \citep{ukwatta2026mitigation}, and sets limits on how much
error mitigation can recover \citep{stilck2021noisylimits,
takagi2022mitigationlimits}.

The work closest to our question is \citet{annis2026expressibility}, who study
which properties of a circuit predict its performance under simulated noise
for small chemistry problems, and \citet{lakhdarhamina2025tunable}, who
benchmark one quantum network on both trapped-ion and superconducting
hardware. What we add is a predictor that lives in the classical part of the
model instead of in the circuit, tested on real hardware of both kinds, for PDE
solvers. Known trainability limits of variational circuits
\citep{mcclean2018barren, cerezo2025simulability} and the difficulty of
training large physics-informed quantum networks from noisy measurements
\citep{boneberg2026largescale} are part of the reason we keep our claim narrow.

\section{Methods}
\label{sec:models}

In this section we describe the equation we solve, how a physics-informed
network is trained, the structure of our quantum models, the three encodings we
compare, and our training setup.

\subsection{Problem setup: the Helmholtz equation}
\label{sec:problem}

We use the Helmholtz equation on the square $[-1,1]^2$,
\begin{equation}
    \nabla^2 u(x_1,x_2) + \lambda\, u(x_1,x_2) = f(x_1,x_2),
    \qquad u = 0 \text{ on the boundary},
    \label{eq:helmholtz}
\end{equation}
with $\lambda = 1$. Here $u$ is the unknown solution, $\nabla^2 u$ is the
Laplacian (the sum of the second derivatives of $u$ in $x_1$ and in $x_2$), and
$f$ is a known forcing term. Instead of picking $f$ and then trying to find
$u$, we choose the answer first, as a product of sine waves,
\begin{equation}
    u(x_1,x_2) = \sin(a_1 \pi x_1)\,\sin(a_2 \pi x_2),
    \label{eq:target}
\end{equation}
and then work out the forcing $f$ that makes it the exact solution. This
approach is called a manufactured solution, and it is the reason we can report
an exact error: we know the true answer. Three targets appear in this paper.
The main one has one bump in each direction, $(a_1,a_2) = (1,1)$. A harder one
has four bumps in the second direction, $(1,4)$, and we use it as a stress
test. A middle one, $(1,2)$, is used as a supporting check.

\subsection{Physics-informed loss function}
\label{sec:loss}

A PINN is a function $\hat u(x)$ with trainable parameters. It is trained so
that the left side of Eq.~\eqref{eq:helmholtz} matches the right side at a set
of training points inside the square, called collocation points, and so that it
equals zero on the boundary. The training loss is
\begin{equation}
    \mathcal{L} = \frac{1}{N}\sum_{i=1}^{N}
    \big(\nabla^2 \hat u(x_i) + \lambda \hat u(x_i) - f(x_i)\big)^2
    + w\,\mathcal{L}_{\mathrm{boundary}},
    \label{eq:loss}
\end{equation}
where the derivatives are computed using automatic differentiation
\citep{raissi2019pinn}. The first term is called the residual, and it measures
how badly the equation is broken at the training points. If $\hat u$ were the
exact solution, every term in this sum would be zero.

For our main runs, we remove the boundary term completely by building the
boundary condition directly into the model. To do this, the output of the
network is multiplied by an envelope $B(x)$ that is exactly zero on the edges
and close to one inside the domain \citep{lagaris1998ann},
\begin{equation}
    \hat u(x) = B(x)\, r(x), \qquad
    B(x) = \prod_{j=1}^{2}\big(1 - e^{-s\, d_j(x)}\big),
    \label{eq:envelope}
\end{equation}
where $d_j(x)$ is the distance from $x$ to the nearest edge in direction $j$,
as a fraction of the domain width, and $s = 10$. Each factor
$1 - e^{-s\, d_j(x)}$ is zero when $x$ is on an edge (since $d_j = 0$ there)
and quickly gets close to one as $x$ moves away from the edge, with $s$
controlling how quickly this happens. Because of this, $\hat u$ satisfies the
boundary condition automatically no matter what $r(x)$ outputs, so the boundary
term is always zero and the training loss is just the residual.

\subsection{Quantum PINN architecture}
\label{sec:architecture}

\begin{figure}[t]
    \centering
    \includegraphics[width=0.85\linewidth]{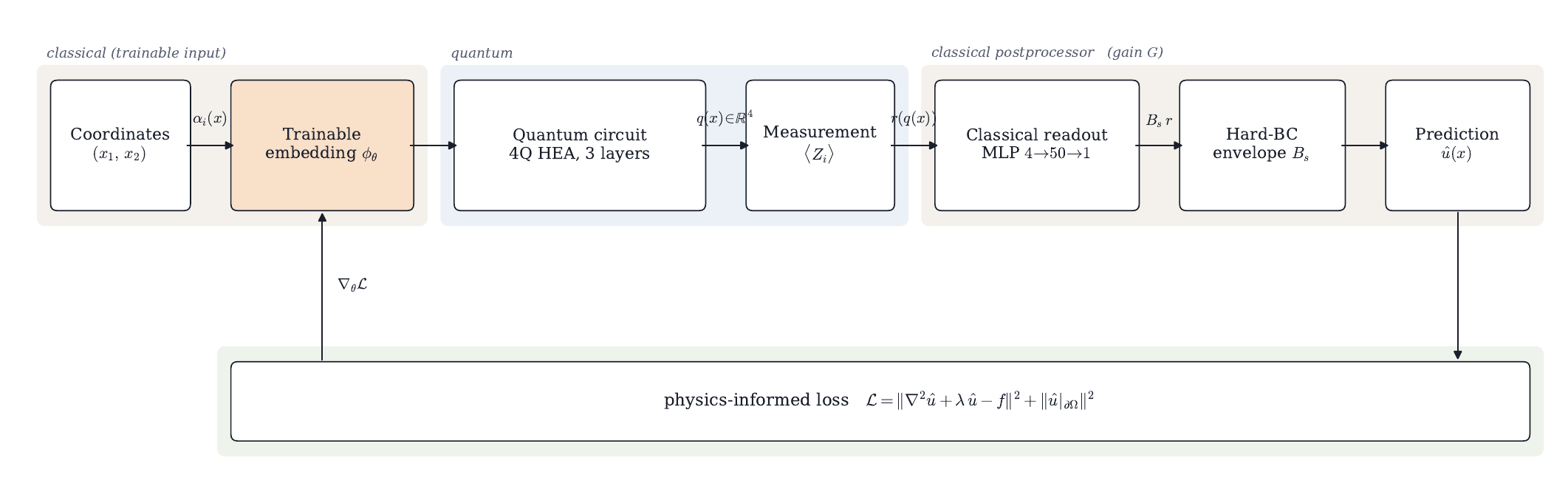}
    \caption{The full model, from left to right. The coordinates come in, are
    turned into rotation angles (the encoding), go through a 4-qubit circuit,
    and are measured to give four numbers. These four numbers then go through a
    small classical network (the postprocessor) and the boundary envelope to
    produce the answer. The gain from Sec.~\ref{sec:gain} is a property of the
    two rightmost blocks.}
    \label{fig:dataflow}
\end{figure}

\begin{figure}[t]
    \centering
    \includegraphics[width=0.9\linewidth]{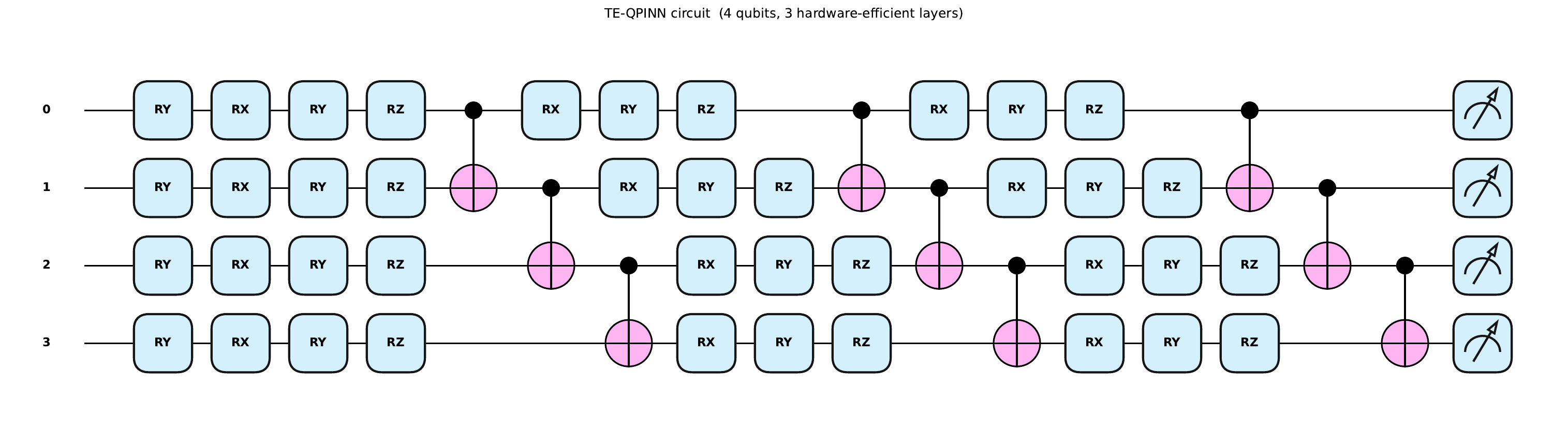}
    \caption{The circuit used for every hardware result. Each qubit receives
    one rotation angle from the encoding, followed by three layers of the same
    block: three rotations per qubit and then a chain of CNOT gates. Each qubit
    is measured at the end.}
    \label{fig:circuit}
\end{figure}

Figure~\ref{fig:dataflow} shows the full model. Every quantum model in this
paper has the same overall structure. The coordinates $(x_1,x_2)$ are first
rescaled to $[-0.95,0.95]$, and then converted into one rotation angle per
qubit. The circuit, shown in Figure~\ref{fig:circuit}, is a 4-qubit
hardware-efficient ansatz \citep{kandala2017hea}. It has three layers, where
each layer applies rotations $R_X$, $R_Y$, $R_Z$ with trainable angles to every
qubit, followed by a chain of CNOT gates. At the end of the circuit, each qubit
is measured in the $Z$ basis, which gives four numbers between $-1$ and $1$.
These four numbers go into the postprocessor, which is a network with one
hidden layer of width 50 and tanh activation, and it outputs a single number.
That number is then multiplied by the envelope $B(x)$ to give $\hat u(x)$. We
built and trained all models using PennyLane and PyTorch
\citep{bergholm2018pennylane}.

\subsection{Encoding strategies}
\label{sec:encodings}

The only difference between our quantum models is the step that turns the
coordinates into rotation angles, which is called the encoding. We compare
three encodings.

\paragraph{Repeat.}
The rescaled coordinates are used directly as the angles. They are tiled
across the qubits as $(x_1, x_2, x_1, x_2)$ and encoded once before the
circuit. Nothing in this step is learned, so this is our plain baseline, and we
also refer to it as the fixed-angle baseline in the rest of the paper.

\paragraph{Trainable embedding (TE).}
A small classical network $\phi$ with two hidden layers of width 10 takes in
the coordinates and outputs a scale for each qubit. The angle for qubit $i$ is
\begin{equation}
    \alpha_i(x) = \phi_i(x)\, x_{i \bmod 2},
    \label{eq:te}
\end{equation}
following \citet{berger2025trainable}. If $\phi$ is constant, this is the same
as the repeat encoding. If it is not, the network has effectively learned a
coordinate system of its own.

\paragraph{Data re-uploading.}
This uses the same tiled coordinates as repeat, but instead of encoding them
once, they are encoded again before every one of the three circuit layers
\citep{perezsalinas2020reupload}. Since the coordinates are data and not
weights, this does not add any extra parameters.

The choice of encoding decides what the circuit is able to represent. A circuit
with angle encoding computes a Fourier series in the coordinates, meaning its
output is a sum of sine and cosine waves, and the frequencies it can reach are
set by how many times the coordinates are encoded \citep{schuld2021encoding}.
Encoding the input only once, as repeat does, limits the circuit to frequency
one. This is why repeat can fit the one-bump target but not the four-bump one.
TE gets around this by scaling the input nonlinearly, and re-uploading gets
around it by encoding the input three times.

Table~\ref{tab:params} gives the parameter counts. TE has more parameters than
repeat because of the extra network $\phi$, while re-uploading has exactly the
same count as repeat. This is the main reason re-uploading is included in this
paper: it lets us separate ``the circuit sees the input in a flexible way''
from ``the model has more parameters''.

\begin{table}[t]
\centering
\small
\begin{tabular}{lrrrr}
\toprule
Model (4 qubits, 3 layers) & Circuit & Encoding & Postprocessor & Total\\
\midrule
Repeat & 36 & 0 & 301 & 337\\
Data re-uploading & 36 & 0 & 301 & 337\\
Trainable embedding & 36 & 184 & 301 & 521\\
Classical network (no circuit) & -- & -- & -- & 2751\\
\bottomrule
\end{tabular}
\caption{Trainable parameter counts. The circuit has 3 angles per qubit per
layer. The postprocessor is $4\to50\to1$. The classical baseline is a plain
network with a similar design to the one in \citet{farea2025qcpinn}.}
\label{tab:params}
\end{table}

\subsection{Training details}
\label{sec:training}

We train with L-BFGS \citep{liu1989lbfgs}, a second-order optimizer, using a
strong Wolfe line search, following \citet{berger2025trainable}. The
collocation points are sampled once and then kept fixed, because the line
search needs the objective to stay the same from one step to the next.
Following the naming in our code, we call one training round an epoch. Each
epoch is one call to the optimizer, and each call takes up to 20 internal
steps on those fixed points. This means 100 epochs is up to 2000 optimizer
steps, not 100 small updates, which is why the loss curves drop so quickly.

Training a quantum model is slow, because the circuit has to be simulated for
every training point at every step. On the harder target, 1000 epochs took 6
minutes for the classical network but about 3 hours and 18 minutes for each
quantum model. The matched comparisons below use 100 epochs with 1000
collocation points, which takes 13 to 16 minutes per model. We mention this
because it explains one limitation of this paper: not every run was trained
until its loss curve flattened out, and Section~\ref{sec:curves} shows which
ones were.

\section{Hardware Evaluation and the Gain Metric}
\label{sec:protocol}

This section describes how we evaluate models on hardware, defines the gain,
and explains why we expect the gain to predict hardware error.

\subsection{Evaluation protocol}
\label{sec:evalprotocol}

We evaluate every model under one fixed protocol, since otherwise the results
could not be compared. Each model is asked for its answer at 16 points, which
form a $4\times4$ grid inside the square. Each of those points needs its own
circuit run, and each circuit is run 512 times and averaged. The final output
is passed through a tanh so that one extreme reading cannot turn into an
extreme answer. On the IonQ machine, we leave its built-in debiasing switched
on. Circuits are translated to each machine's native gates using the lightest
optimization setting. We then report the relative $L_2$ error and correlation
against the exact answer at those 16 points. Table~\ref{tab:protocol} lists
these settings for every row of Table~\ref{tab:headline-results}.

\begin{table*}[t]
\centering
\footnotesize
\setlength{\tabcolsep}{4pt}
\begin{tabular}{llrrrrlll}
\toprule
Setting & Model & Qubits & Layers & Params & $s_{\mathrm{bc}}$ & Grid & Shots & Output / mitigation\\
\midrule
Clean dense eval & Classical PINN & -- & -- & 2751 & 10.0 & $100\times100$ & -- & identity\\
Clean dense eval & TE-QPINN & 4 & 3 & 521 & 10.0 & $100\times100$ & -- & identity\\
Clean dense eval & Repeat QPINN & 4 & 3 & 337 & 10.0 & $100\times100$ & -- & identity\\
IonQ sim & TE-QPINN & 4 & 3 & 521 & 10.0 & $4\times4$ & 512 & tanh\\
IonQ sim & Repeat QPINN & 4 & 3 & 337 & 10.0 & $4\times4$ & 512 & tanh\\
IonQ QPU & TE-QPINN & 4 & 3 & 521 & 10.0 & $4\times4$ & 512 & tanh / debias\\
IonQ QPU & Repeat QPINN & 4 & 3 & 337 & 10.0 & $4\times4$ & 512 & tanh / debias\\
IBM fake sim & TE-QPINN & 4 & 3 & 521 & 10.0 & $4\times4$ & 512 & tanh\\
IBM fake sim & Repeat QPINN & 4 & 3 & 337 & 10.0 & $4\times4$ & 512 & tanh\\
IBM QPU & TE-QPINN & 4 & 3 & 521 & 10.0 & $4\times4$ & 512 & tanh\\
IBM QPU & Repeat QPINN & 4 & 3 & 337 & 10.0 & $4\times4$ & 512 & tanh\\
\bottomrule
\end{tabular}
\caption{Evaluation protocol for the best-found checkpoint comparison. Clean evaluation uses a dense $100\times100$ grid, while hardware-style evaluation uses sparse $4\times4$ interior grids with 512 shots and a tanh output override. The matched-training-budget fairness ablation in Table~\ref{tab:matched-fairness} uses the same hardware-style evaluation protocol but identical L-BFGS training budgets for TE and repeat.}
\label{tab:protocol}
\end{table*}

We used four backends: a simulator with IonQ Forte's published noise model, an
IBM simulator with a published device noise model (Brisbane, Torino, or
Marrakesh, depending on the run), the real IonQ Forte
processor \citep{chen2024forte}, which uses trapped ions, and the real IBM
Marrakesh processor \citep{ibm2026heronbench}, which uses superconducting
circuits. Since the two real machines fail in physically different ways,
agreement between them is evidence that an effect comes from the model and not
from one particular machine.

The protocol itself also costs some accuracy, and it is important to know how
much. When we run our nearly perfect classical network through the same 16
squashed points, it gets an error of 16.0\%, even though its error on the dense
grid is only 0.019\%. The tanh is the main reason for this: since
$\tanh(1) = 0.76$, a true peak of 1 can never come back higher than 0.76. A
noiseless quantum model under the same protocol sits at around 24\%. So
roughly 16 points of every hardware error reported below come from the
protocol, about 8 come from the circuit, and the rest comes from the machine.

\subsection{Definition of the gain}
\label{sec:gain}

Before any model is sent to a backend, we record one extra number. The
postprocessor turns the four measured values into the answer, and the gain
measures how steep that mapping is. A steep mapping turns a small error in the
four values into a large error in the answer, while a shallow one does not.

We compute the gain one point at a time. Take one of the 16 test points. If we
nudge one of the four measured values slightly and see how much the final
answer moves, that amount is the slope with respect to that value. Four values
give four slopes. We combine them into one number the same way the diagonal of
a box comes from its side lengths: square them, add them, and take the square
root. This gives the steepness at that point. We repeat this at all 16 points
and keep the largest value, because the worst point is the one that causes the
most damage on hardware. Written as an equation,
\begin{equation}
    G = \max_{x \in \text{grid}}
    \Big\| \nabla_{q}\big[B(x)\, r(q)\big]\Big|_{q = q(x)} \Big\|_2 ,
    \label{eq:gain}
\end{equation}
where $q(x)$ is the vector of four measurements the circuit produces at $x$,
$r$ is the postprocessor, and $B$ is the envelope. In other words, the
gradient $\nabla_q[\cdot]$ is the vector of the four slopes described above,
and $\|\cdot\|_2$ is its length. Two details are important here. First, the
derivative is taken with respect to the four measured values, not with respect
to the coordinates. Second, it is evaluated at the values the circuit actually
produces, so the gain is local: the postprocessor could be steep in some
region the circuit never visits, and that would not count. The slopes come
from the same automatic differentiation that is used to train the network, so
the whole calculation runs in seconds and does not need any quantum hardware.

\subsection{Theoretical motivation: why gain should predict hardware error}
\label{sec:bound}

In this section we give a simple argument for why the gain should be connected
to hardware error. The basic idea is to look at what happens to the model's
output when its measurements are slightly off, using a first-order (linear)
approximation. This is the same kind of reasoning that is used to study how
sensitive a neural network is to small changes in its input
\citep{szegedy2014intriguing}. We go through the argument in steps.

\paragraph{Step 1: hardware measurements as simulator measurements plus an error.}
On a perfect simulator, the circuit at a point $x$ produces the measurements
$q_{\mathrm{sim}}(x)$. On hardware, the same circuit produces slightly
different measurements because of finite shots and imperfect gates. We write
this as
\begin{equation*}
    q_{\mathrm{hw}} = q_{\mathrm{sim}} + \delta q,
\end{equation*}
where $\delta q$ is a small vector of four errors, one for each measured qubit.
Everything that comes after the circuit (the postprocessor $r$ and the envelope
$B$) is exactly the same in both cases. So the only reason the hardware answer
is different from the simulator answer is $\delta q$.

\paragraph{Step 2: how much the output moves at a single point.}
If $\delta q$ is small, we can approximate the change in the output using a
first-order Taylor expansion. This says that the change in the output is
approximately the gradient of the output with respect to $q$ (the four slopes
from Section~\ref{sec:gain}) dotted with the error vector $\delta q$:
\begin{equation}
    \hat u_{\mathrm{hw}}(x) - \hat u_{\mathrm{sim}}(x) \;\approx\;
    \nabla_{q}\big[B(x)\, r(q)\big]\Big|_{q = q_{\mathrm{sim}}(x)} \cdot\, \delta q(x).
    \label{eq:taylor}
\end{equation}
The Cauchy--Schwarz inequality says that the dot product of two vectors can
never be bigger than the product of their lengths. The length of the gradient
in Eq.~\eqref{eq:taylor} is exactly the steepness at the point $x$, which we
write as $G(x)$ (this is the quantity inside the maximum in
Eq.~\eqref{eq:gain}, so $G(x) \le G$). This gives
\begin{equation}
    \big|\hat u_{\mathrm{hw}}(x) - \hat u_{\mathrm{sim}}(x)\big|
    \;\le\; G(x)\, \|\delta q(x)\|_2 .
\end{equation}
In words: at any single point, the error that the hardware adds to the output
is at most the local gain times the size of the measurement error. A model with
a large gain can turn a small measurement error into a large output error,
while a model with a small gain cannot.

\paragraph{Step 3: from one point to the whole grid.}
The hardware error we actually report compares the hardware output to the true
answer $u$, not to the simulator output. We can split this into two pieces,
\begin{equation*}
    \hat u_{\mathrm{hw}} - u
    = \underbrace{(\hat u_{\mathrm{hw}} - \hat u_{\mathrm{sim}})}_{\text{added by the hardware}}
    + \underbrace{(\hat u_{\mathrm{sim}} - u)}_{\text{already there in simulation}} .
\end{equation*}
By the triangle inequality, the size of the total error is at most the sum of
the sizes of the two pieces. The first piece is bounded at every point by
Step 2, and since $G(x) \le G$ everywhere, its size over the whole grid is at
most $G$ times the size of $\delta q$ over the grid. The second piece is just
the error the model already had on the simulator. Taking the $L_2$ norm over
the grid and dividing by $\|u\|_2$ to make the error relative, as in
Section~\ref{sec:terms}, gives
\begin{equation}
    \mathrm{err}_{\mathrm{hw}} \;\lesssim\;
    \frac{G\,\|\delta q\|_2}{\|u\|_2} \;+\; \mathrm{err}_{\mathrm{sim}} .
    \label{eq:bound}
\end{equation}
Here $\|\delta q\|_2$ is the size of the measurement error over all the grid
points, and the symbol ``$\lesssim$'' means ``approximately less than or equal
to'', because the bound relies on the first-order approximation from Step 2.
The first term is the machine's error magnified by the gain. The second term
is the floor the model had before any noise was added.

\paragraph{Step 4: where $\delta q$ comes from.}
The measurement error $\delta q$ has two sources. The first is finite shots.
Each shot returns either $+1$ or $-1$, so the variance of a single shot is at
most 1, and averaging over $N$ shots brings the variance per value down to at
most $1/N$ \citep{cerezo2021vqa}. For $N = 512$ this gives a standard deviation
of at most $1/\sqrt{512} \approx 0.04$, which is where the $\pm 0.04$ in
Section~\ref{sec:terms} comes from. The second source is gate noise, which at a
fixed protocol does not depend on which model is being run. So at a fixed
protocol, the only model-dependent quantity in the first term of
Eq.~\eqref{eq:bound} is $G$.

\paragraph{Step 5: what this predicts for a log-log plot.}
Eq.~\eqref{eq:bound} suggests two extreme cases. If the first term is much
bigger than the second, the hardware error grows in proportion to $G$, that
is, $\mathrm{err}_{\mathrm{hw}} \propto G$. Taking the log of both sides gives
$\log(\mathrm{err}_{\mathrm{hw}}) = \log(G) + \text{constant}$, so a plot of log
error against log gain would be a straight line with slope one. On the other
hand, if the floor $\mathrm{err}_{\mathrm{sim}}$ is much bigger, the hardware
error does not depend on $G$ at all and the slope would be zero. Our measured
slope of 0.45 (Section~\ref{sec:results}) sits between these two cases, which
means both terms matter at 512 shots. This also gives a prediction we can test
in the future: using fewer shots makes $\delta q$ bigger, which makes the first
term more important, so the slope should move toward one.

\section{Results}
\label{sec:results}

The main takeaway of this section is that one number, computed on a laptop
before a model ever touches a quantum computer, tells us how well that model
will do once it gets there.

\subsection{Gain predicts hardware error}
\label{sec:mainresult}

\begin{figure}[t]
    \centering
    \includegraphics[width=0.75\linewidth]{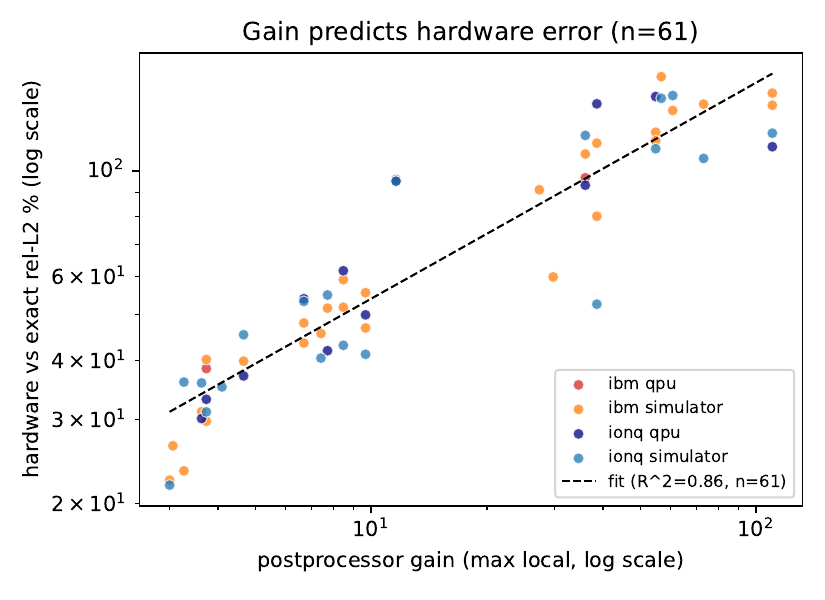}
    \caption{The main result. Each dot is one trained model run on one
    backend. The gain, measured beforehand, is on the horizontal axis, and the
    error the model produced on that backend is on the vertical axis. Both
    axes are logarithmic. The dashed line is the fit of Eq.~\eqref{eq:fit}.}
    \label{fig:gain}
\end{figure}

Figure~\ref{fig:gain} covers 61 model-backend evaluations, using 22 different
trained models on the four backends. The models include all three encodings;
all are 4-qubit circuits (21 with three layers and one with two). As the figure shows, the
dots line up. A least-squares fit gives
\begin{equation}
    \log(\mathrm{err}) = 2.94 + 0.45\,\log(G), \qquad R^2 = 0.857 .
    \label{eq:fit}
\end{equation}
Since most models appear more than once in the plot (once for each backend),
the 61 dots are not independent. To account for this, we cluster the standard
error by model \citep{liang1986clusterrobust, cameron2015clusterrobust,
mackinnon2023clusterrobust}, which basically treats all evaluations of the same
model as one group so that repeated models are not over-counted. Even with
this correction, the 95\% confidence interval for the slope is $[0.39, 0.52]$. The full statistics are in
Table~\ref{tab:gain-stats}. Undoing the logarithms, the relation becomes
$\mathrm{err} \approx 19\,G^{0.45}$. In practical terms, ten times the gain
costs about three times the error.

\begin{table*}[t]
\centering
\footnotesize
\begin{tabular}{lcccc}
\toprule
Statistic & Value & 95\% CI & $p$ & $n$\\
\midrule
OLS slope (naive SE) & 0.453 & [0.406,\, 0.501] & $< 10^{-77}$ & 61\\
OLS slope (cluster-robust SE, $G=22$) & 0.453 & [0.389,\, 0.517] & $< 10^{-48}$ & 61\\
Full-data $R^2$ & 0.857 & -- & -- & 61\\
Leave-one-checkpoint-out $R^2$ (mean / min / max) & 0.857 / 0.844 / 0.894 & -- & -- & 22\\
\midrule
\multicolumn{5}{l}{Per-backend OLS regressions:}\\
\quad IonQ realistic sim slope ($R^2=0.81$) & 0.426 & -- & -- & 19\\
\quad IBM fake sim slope ($R^2=0.93$) & 0.483 & -- & -- & 27\\
\quad IonQ Forte QPU slope ($R^2=0.82$) & 0.447 & -- & -- & 12\\
\quad IBM Marrakesh QPU slope ($R^2=0.76$) & 0.407 & -- & -- & 3\\
\bottomrule
\end{tabular}
\caption{Cluster-robust statistics for the headline log--log gain-vs-hardware-error regression. The $n$ controlled rows come from $G$ unique checkpoints; cluster-robust standard errors use the Liang--Zeger (CR1) formula, clustering by checkpoint. The naive OLS standard error treats all rows as independent and therefore understates uncertainty. Leave-one-checkpoint-out cross-validation iteratively drops one checkpoint's rows and refits the regression. Per-backend regressions show the relationship is consistent on each individual backend, not an artifact of pooling.}
\label{tab:gain-stats}
\end{table*}

The relation works forward, not only backward. The re-uploading model had a
gain of 5.3 before it was sent anywhere. The line predicts 40.5\% error for that
gain, and the IonQ processor returned 36.4\%. The best trainable-embedding model
had a gain of 3.7, which predicts 34.4\%, and it returned 33.1\%. The fixed-angle
baseline had a gain of 36.0, which predicts 96.2\%, and it returned 93.2\%. These
three models are an order of magnitude apart in gain and were trained under
different budgets, and the same line catches all three. These
predictions use the fitted slope and intercept before rounding
(Table~\ref{tab:gain-stats}); the rounded form in Eq.~\eqref{eq:fit} gives
40.2\%, 34.2\%, and 94.9\% for the three models in the order above.

\subsection{Performance on real hardware}
\label{sec:hardware}

\begin{figure}[t]
    \centering
    \includegraphics[width=0.85\linewidth]{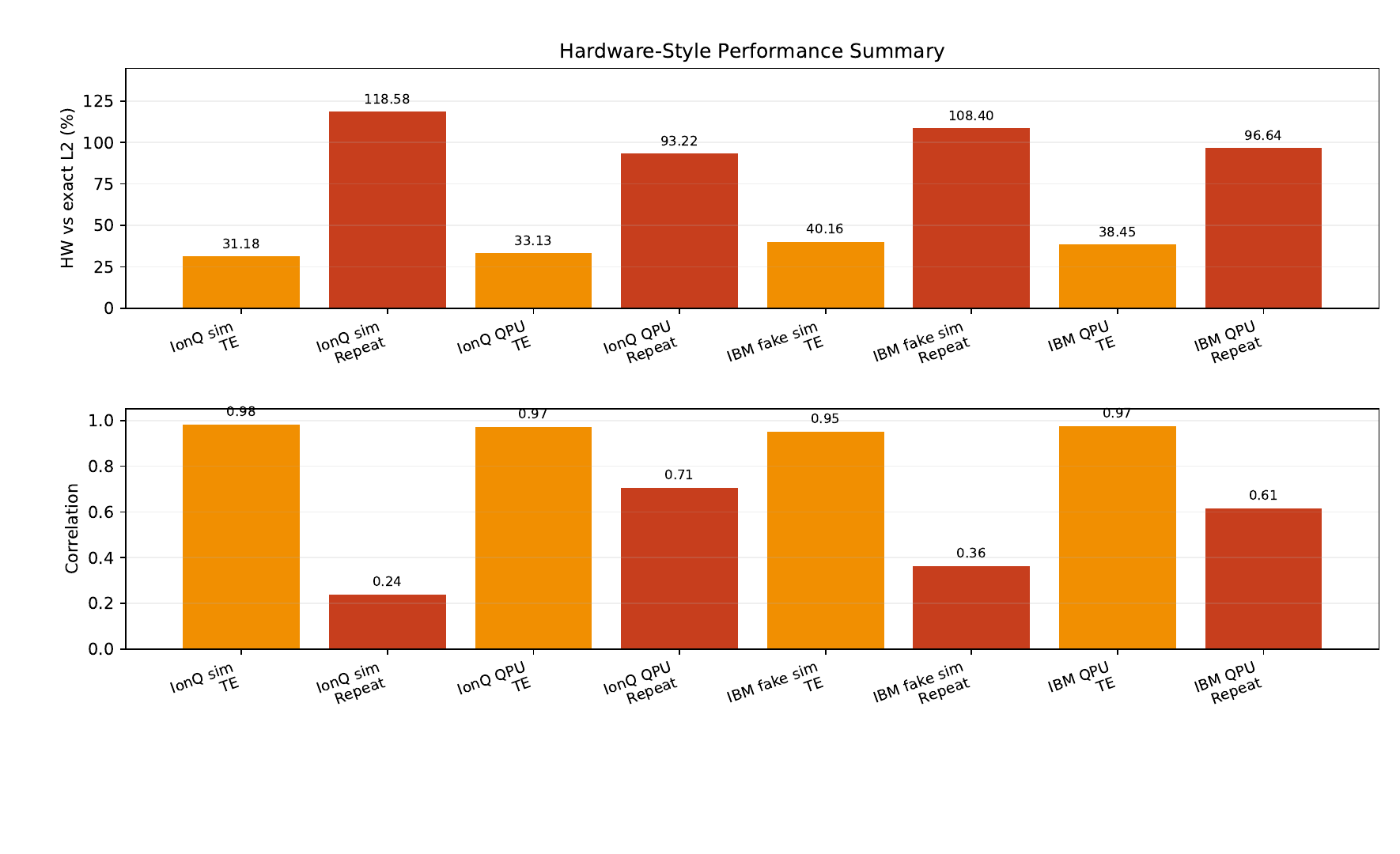}
    \caption{Error (top) and correlation (bottom) for the trainable-embedding
    model and the fixed-angle baseline on all four backends, for the deployed
    checkpoints of Table~\ref{tab:headline-results}. Lower error is better and
    higher correlation is better.}
    \label{fig:hardware}
\end{figure}

Figure~\ref{fig:hardware} and Table~\ref{tab:headline-results} show where
these numbers come from. The trainable-embedding model stays between 31\% and
40\% error on every backend, with correlation between 0.95 and 0.98, so the
shape of the solution survives. The fixed-angle baseline is near or above
100\% error, with correlation between 0.24 and 0.71. As mentioned in
Section~\ref{sec:terms}, 100\% is the score you get by answering zero
everywhere, so the baseline does not produce a usable solution on any backend.
The two real machines also agree with each other.

\begin{table*}[t]
\centering
\small
\begin{tabular}{lrrr}
\toprule
Metric & Classical PINN & TE-QPINN & Repeat QPINN\\
\midrule
Clean rel. $L_2$ (\%) & 0.019 & 1.704 & 0.843\\
IonQ sim: HW vs exact (\%) & -- & 31.178 & 118.585\\
IonQ sim: correlation & -- & 0.982 & 0.238\\
IonQ QPU: HW vs exact (\%) & -- & 33.134 & 93.220\\
IonQ QPU: correlation & -- & 0.970 & 0.705\\
IBM fake sim: HW vs exact (\%) & -- & 40.158 & 108.397\\
IBM fake sim: correlation & -- & 0.952 & 0.362\\
IBM QPU: HW vs exact (\%) & -- & 38.446 & 96.643\\
IBM QPU: correlation & -- & 0.974 & 0.613\\
\bottomrule
\end{tabular}
\caption{Best-found checkpoint comparison under a matched evaluation protocol. This table is not an identical-training-budget comparison; the fully matched training-budget ablation is reported in Table~\ref{tab:matched-fairness}. Lower $L_2$ is better and higher correlation is better.}
\label{tab:headline-results}
\end{table*}

\begin{figure}[t]
    \centering
    \includegraphics[width=\linewidth]{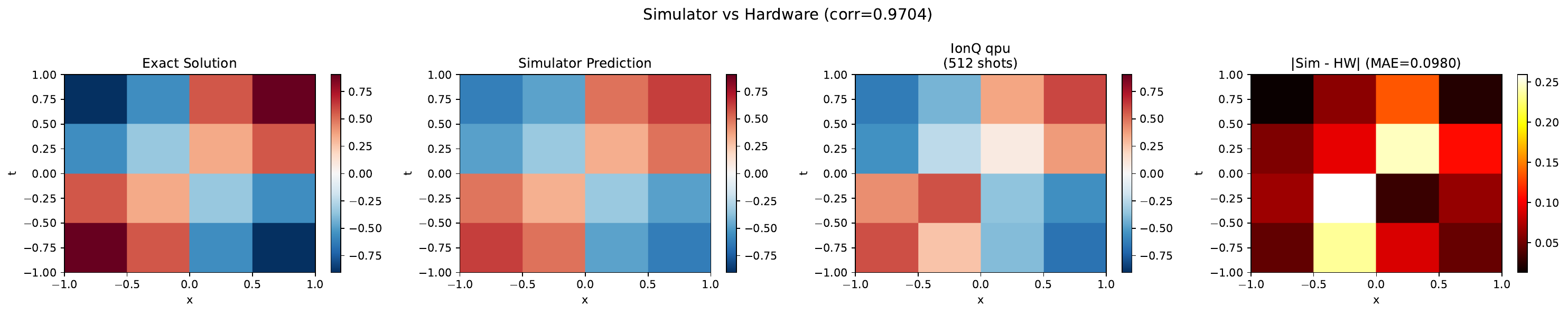}
    \caption{The trainable-embedding model on the real IonQ Forte processor.
    From left to right: the exact answer at the 16 test points, the noiseless
    simulator, the real machine at 512 shots, and the difference between the
    last two. The machine keeps the pattern, with correlation 0.970, but the
    peaks are pulled toward zero. That lost height is the 33\% error.}
    \label{fig:ionq}
\end{figure}

\begin{figure}[t]
    \centering
    \includegraphics[width=\linewidth]{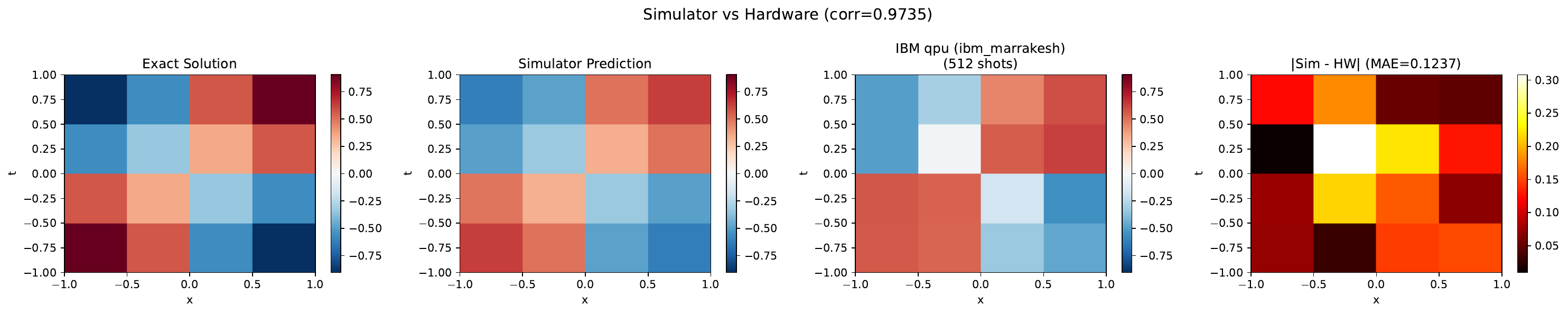}
    \caption{The same model on the real IBM Marrakesh processor, with
    correlation 0.974 and error 38\%. A different machine, built from
    superconducting circuits instead of trapped ions, gives the same picture.}
    \label{fig:ibm}
\end{figure}

Figures~\ref{fig:ionq} and~\ref{fig:ibm} show the same results as pictures. On
both machines, the pattern of the solution is right but the amplitude is
compressed. This is why we report correlation alongside error: a model can
keep the shape while losing the scale, and the two numbers tell us different
things.

\subsection{Simulation accuracy does not predict hardware performance}
\label{sec:cleanvshw}

The result we did not expect is also the one we think matters most. One
trainable-embedding model, trained on the harder four-bump target and then
fine-tuned, reached 1.38\% error on the noiseless simulator, which was the best
clean result we got on that target. However, its gain was 70, and on hardware
it did not produce a usable solution. A different model on the one-bump target
had a worse clean error of 1.70\% but a gain of only 3.7. It returned 33.13\%
error with 0.970 correlation on IonQ Forte, and 38.45\% error with 0.974
correlation on IBM Marrakesh. If we had chosen which model to send to hardware
by looking at clean accuracy, we would have sent the one that failed. Choosing
by gain sends the one that worked.

\begin{figure}[t]
    \centering
    \includegraphics[width=0.75\linewidth]{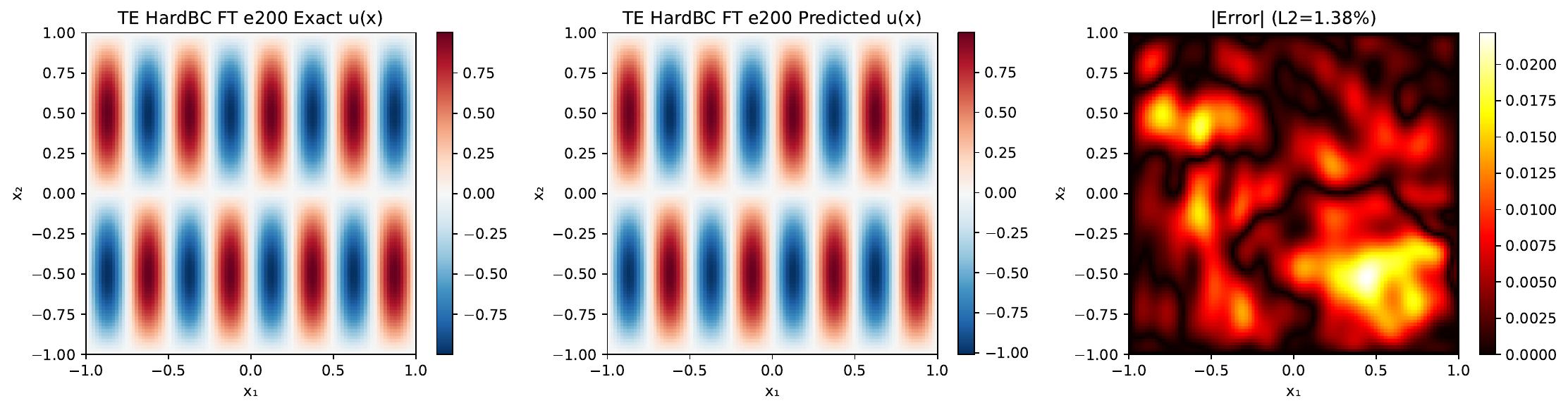}
    \caption{The high-gain model on the harder target after fine-tuning. The
    clean solution is excellent at 1.38\% error, but the gain is 70, and the
    model is fragile on hardware despite its clean accuracy.}
    \label{fig:hardgain}
\end{figure}

Figure~\ref{fig:hardgain} shows this model. In simulation, nothing looks wrong
with it. The problem stays invisible until you either compute the gain or pay
for the hardware run.

\subsection{Matched-budget comparison of encodings}
\label{sec:matched}

\begin{figure}[t]
    \centering
    \includegraphics[width=0.85\linewidth]{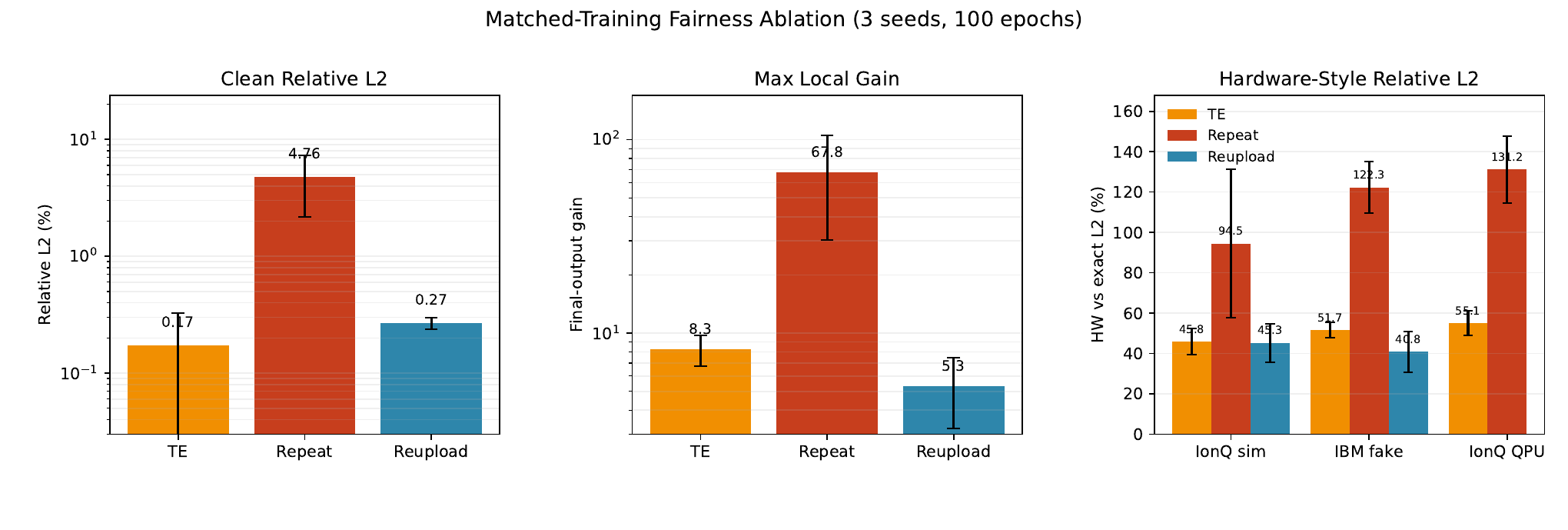}
    \caption{The three encodings under identical training and evaluation,
    three seeds each. Trainable embedding and re-uploading reach low error,
    low gain, and good hardware transfer. The fixed-angle baseline does not.}
    \label{fig:fairness}
\end{figure}

The deployed trainable-embedding model and the deployed baseline were not
trained for the same number of epochs, so Table~\ref{tab:headline-results} on
its own cannot show that the encoding is responsible for the difference. To
check this, we trained all three encodings under identical settings (100
epochs, 1000 collocation points, hard boundary, and three seeds each) and
evaluated every one of them on both simulators and on the real IonQ processor.
Table~\ref{tab:matched-fairness} and Figure~\ref{fig:fairness} show the
results.

\begin{table*}[t]
\centering
\small
\begin{tabular}{lccc}
\toprule
Metric & TE-QPINN & Repeat QPINN & Reupload QPINN\\
\midrule
Clean rel. $L_2$ (\%) & 0.173 $\pm$ 0.156 & 4.764 $\pm$ 2.582 & 0.268 $\pm$ 0.031\\
Gain (max local) & 8.275 $\pm$ 1.501 & 67.848 $\pm$ 37.537 & 5.331 $\pm$ 2.119\\
IonQ sim: HW vs exact (\%) & 45.789 $\pm$ 6.462 & 94.513 $\pm$ 36.673 & 45.322 $\pm$ 9.494\\
IonQ sim: correlation & 0.903 $\pm$ 0.039 & 0.566 $\pm$ 0.287 & 0.913 $\pm$ 0.062\\
IBM fake sim: HW vs exact (\%) & 51.685 $\pm$ 3.775 & 122.335 $\pm$ 12.872 & 40.836 $\pm$ 10.165\\
IBM fake sim: correlation & 0.872 $\pm$ 0.019 & 0.417 $\pm$ 0.063 & 0.936 $\pm$ 0.061\\
IonQ QPU: HW vs exact (\%) & 55.118 $\pm$ 6.015 & 131.175 $\pm$ 16.545 & 36.398 $\pm$ 5.888\\
IonQ QPU: correlation & 0.848 $\pm$ 0.070 & 0.298 $\pm$ 0.217 & 0.959 $\pm$ 0.025\\
\bottomrule
\end{tabular}
\caption{Matched-training fairness ablation on the redesigned Helmholtz benchmark. TE and repeat use the same L-BFGS budget, batch size, hard boundary envelope, and hardware-style evaluation protocol; entries are mean $\pm$ std across seeds.}
\label{tab:matched-fairness}
\end{table*}

With equal budgets, the trainable-embedding model reaches $0.17\pm0.16\%$
clean error with gain $8.3\pm1.5$, and $55\pm6\%$ error on the real IonQ
machine. The fixed-angle baseline reaches $4.8\pm2.6\%$ clean error with gain
$68\pm38$, and $131\pm17\%$ on the machine. Re-uploading, which has exactly
the same parameter count as the baseline, reaches $0.27\pm0.03\%$ clean error,
the lowest gain of the three at $5.3\pm2.1$, and the best hardware result of
anything we tested, $36\pm6\%$ with correlation $0.96\pm0.03$. We draw two
conclusions from this. First, the advantage of the trainable embedding is not
just a parameter-count effect, since re-uploading has no extra parameters and
does just as well or better. Second, what matters is not the trainable
embedding specifically, but whether the input reaches the circuit in a
flexible way. Both encodings that do this produce low-gain models, and the one
that does not produces high-gain models.

\subsection{Training dynamics and checkpoint selection}
\label{sec:curves}

\begin{figure}[t]
    \centering
    \includegraphics[width=\linewidth]{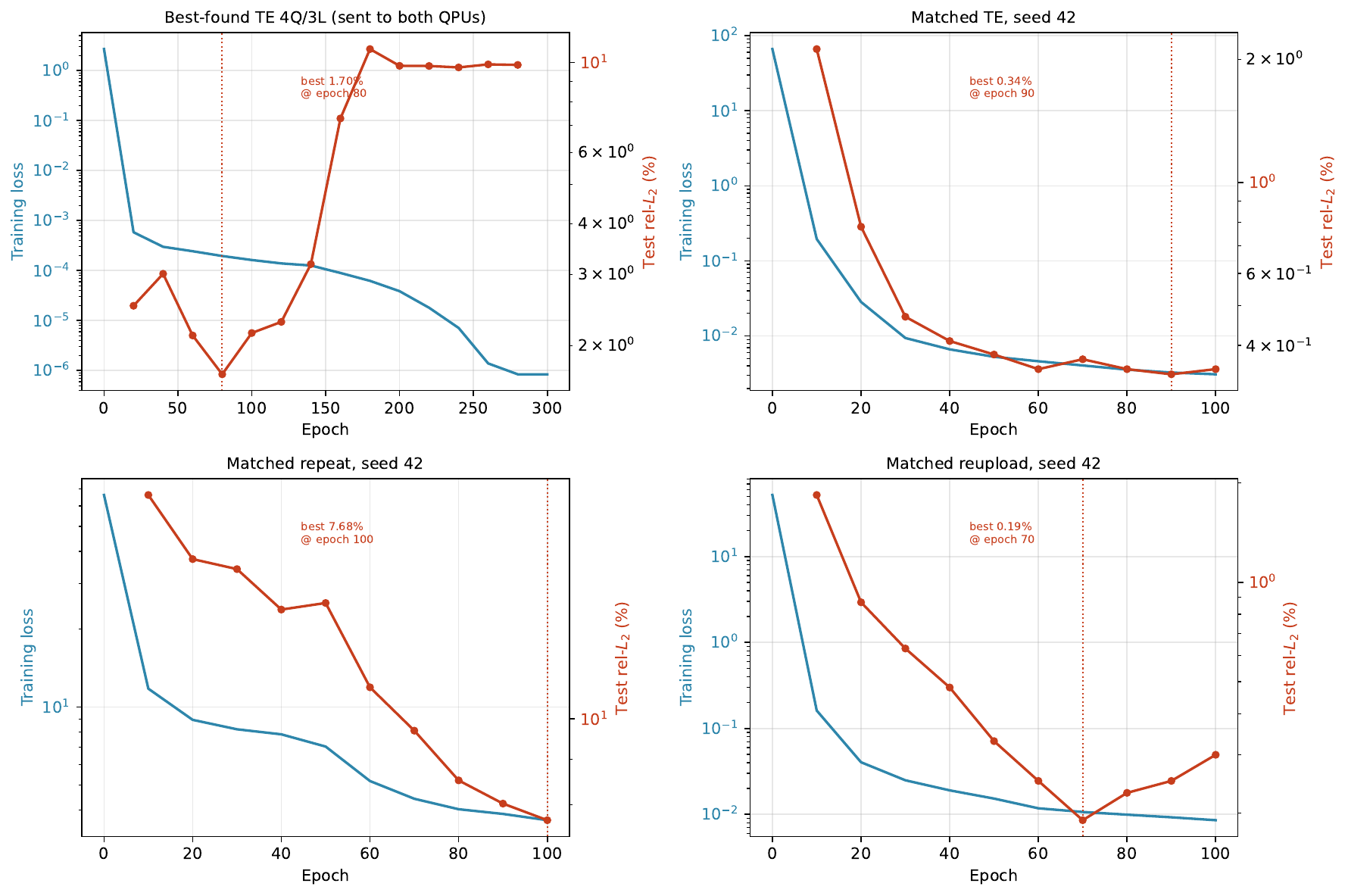}
    \caption{Training loss (blue, left axis) and test error (red, right axis)
    against epoch, both on logarithmic scales. Top left: the model deployed to
    both real machines. Its training loss keeps falling while its test error
    rises after epoch 80, which is overfitting; the dotted line marks the
    epoch that was kept. The other three panels are the matched-comparison
    models of Table~\ref{tab:matched-fairness}, seed 42. Trainable embedding
    and re-uploading flatten out by epoch 60, while the fixed-angle baseline is
    still going down at epoch 100.}
    \label{fig:curves}
\end{figure}

Figure~\ref{fig:curves} shows the loss curves for the main models, and we want
to be upfront about what the top-left panel means. The deployed
trainable-embedding model was trained for 300 epochs on only 64 collocation
points. Its training loss fell from 2.7 to $8\times10^{-7}$. Its test error
fell to 1.70\% at epoch 80, but then rose to about 9.9\% by epoch 300. This is
overfitting, as defined in Section~\ref{sec:terms}: with 521 parameters and
only 64 points, the network found a way to satisfy the equation at the
training points that is wrong in between them. The 1.70\% we report comes from
the epoch-80 checkpoint, which the training code saved because it scored best
against the exact answer. In a real problem the exact answer would not be
available, so this kind of selection is not something a user could repeat.

The matched-comparison models in the other three panels do not have this
problem. They use 1000 collocation points, their training loss and test error
fall together, and they were measured only once, at the final epoch, so no
epoch was selected: the reported number is the last point of the run. The curves
drawn in those three panels come from a second set of runs with the same seeds
and settings, in which the test error was checked every 10 epochs so that its
progression could be plotted. These re-runs reproduce the original training to
within rounding, so the last point on each curve is the reported number.
Checking more often does reveal one thing: for the re-uploading run, epoch 70
scored 0.19\% against 0.30\% at epoch 100, so a user who checked every 10
epochs and kept the best would report 0.19\%. We report the final-epoch
0.30\%.

The bottom-left panel raises a fair objection: the baseline is still improving
when training stops, so comparing at equal epochs makes the other two
encodings look better than they should. Our answer to this is in
Table~\ref{tab:headline-results}. The baseline deployed there was trained for
1000 epochs, ten times longer. It reached 0.84\% clean error, which is good,
and a gain of 36, which is half of the matched value. Even so, it still
returned 93\% and 97\% error on the two real machines. So a well-trained
baseline with a lower gain still fails, and the gain relation still predicts
by how much.

\begin{figure}[t]
    \centering
    \includegraphics[width=\linewidth]{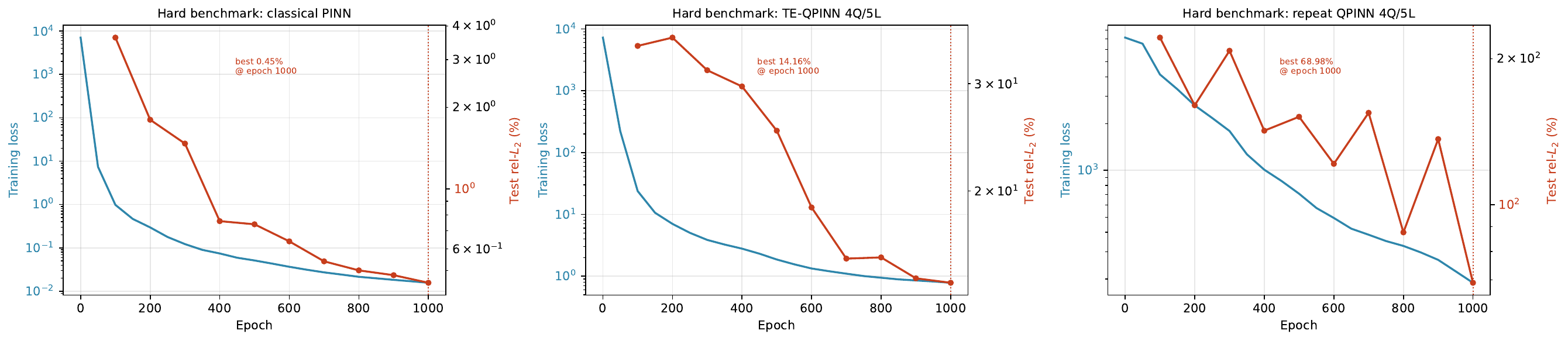}
    \caption{Loss curves on the harder four-bump target, 1000 epochs each.
    The classical network and the trainable-embedding model were both still
    improving when training stopped. The fixed-angle baseline never settles:
    its test error swings between 69\% and 221\% because it cannot represent
    the target's frequency.}
    \label{fig:hardcurves}
\end{figure}

Figure~\ref{fig:hardcurves} shows the curves on the harder target, and the same
reading applies there. None of these runs had converged by 1000 epochs, so the
errors on this target are floors, not limits.

\subsection{Robustness checks}
\label{sec:robustness}

We ran four checks to make sure that the relationship in
Figure~\ref{fig:gain} is not just an accident of how the data was pooled
together.

\paragraph{Per-backend fits.}
Fitting each backend on its own gives slopes of 0.43 for the IonQ simulator,
0.48 for the IBM simulator, 0.45 for the IonQ processor, and 0.41 for the IBM
processor, so the result is not driven by any single backend.

\begin{figure}[t]
    \centering
    \includegraphics[width=0.6\linewidth]{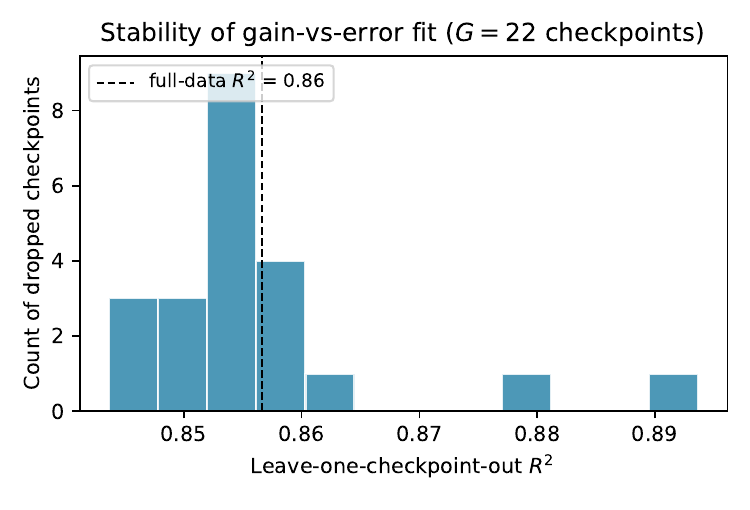}
    \caption{$R^2$ of the gain fit after removing each model in turn. The
    dashed line is the full-data value. No single model carries the result.}
    \label{fig:loocv}
\end{figure}

\paragraph{Leave-one-model-out.}
Removing any one model and refitting gives $R^2$ values between 0.844 and
0.894 (Figure~\ref{fig:loocv}).

\paragraph{Alternative gain definitions.}
We tried four different definitions of the gain, using either the worst point
or the average point, and either with or without the boundary envelope. These
give slopes between 0.42 and 0.48 and lead to the same conclusion each time
(Table~\ref{tab:gain-robustness}).

\begin{table}[t]
\centering
\small
\begin{tabular}{lrrrr}
\toprule
Gain definition & $n$ & slope & intercept & $R^2$\\
\midrule
max,  with envelope & 61 & 0.453 & 2.943 & 0.857\\
max,  no envelope & 61 & 0.416 & 2.922 & 0.735\\
mean, with envelope & 58 & 0.464 & 3.006 & 0.887\\
mean, no envelope & 58 & 0.477 & 2.842 & 0.862\\
\bottomrule
\end{tabular}
\caption{Robustness of the gain--vs--hardware-error regression to the gain definition. Each row repeats the log--log fit on the controlled matched-benchmark, matched-protocol subset (helmholtz $a_1=a_2=\lambda=1$, grid $4\times4$ interior, 512 shots) using a different summary of the per-point Jacobian: maximum or arithmetic mean over the 16 grid points, with or without the boundary envelope factor. The first row is the headline definition used in the main paper. All four definitions give the same qualitative conclusion that higher postprocessor gain predicts higher hardware-vs-exact error.}
\label{tab:gain-robustness}
\end{table}

\begin{figure}[t]
    \centering
    \includegraphics[width=0.85\linewidth]{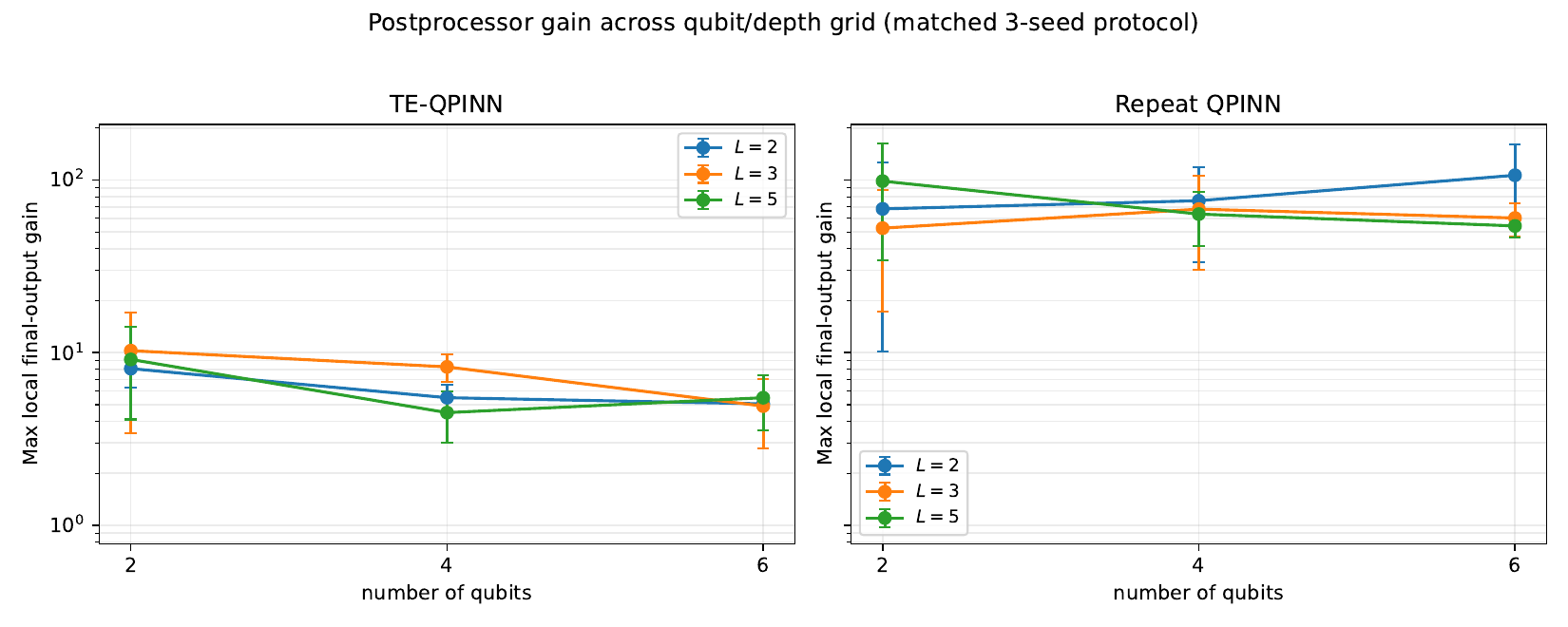}
    \caption{Gain across circuit sizes, three seeds per point. The gap between
    trainable embedding (left) and the fixed-angle baseline (right) is
    consistent, and the 4-qubit 3-layer circuit used for hardware is not an
    outlier.}
    \label{fig:scaling}
\end{figure}

\paragraph{Circuit size.}
The gap between encodings holds across circuit sizes. We trained nine distinct
circuits, every combination of 2, 4, and 6 qubits with 2, 3, and 5 layers
(2Q/2L, 2Q/3L, 2Q/5L, 4Q/2L, 4Q/3L, 4Q/5L, 6Q/2L, 6Q/3L, and 6Q/5L), each with
both encodings and three seeds, for 54 trainings in total. The 4Q/3L circuit is
the one used for every hardware result. Across all nine, the
trainable-embedding gain is between 4.5 and 10.3, while the fixed-angle gain is
between 52.7 and 106.6 (Figure~\ref{fig:scaling} and
Table~\ref{tab:scaling-sweep}, which lists every configuration).

\begin{table*}[t]
\centering
\small
\begin{tabular}{llccc}
\toprule
Mode & Qubits & $L=2$ & $L=3$ & $L=5$\\
\midrule
Repeat QPINN & 2 & 68.09 $\pm$ 57.95 & 52.66 $\pm$ 35.30 & 98.60 $\pm$ 64.24\\
Repeat QPINN & 4 & 75.92 $\pm$ 42.33 & 67.85 $\pm$ 37.54 & 63.52 $\pm$ 22.04\\
Repeat QPINN & 6 & 106.62 $\pm$ 54.02 & 60.30 $\pm$ 13.15 & 54.24 $\pm$ 7.62\\
\midrule
TE-QPINN & 2 & 8.09 $\pm$ 1.79 & 10.28 $\pm$ 6.85 & 9.14 $\pm$ 5.03\\
TE-QPINN & 4 & 5.49 $\pm$ 1.04 & 8.27 $\pm$ 1.50 & 4.50 $\pm$ 1.47\\
TE-QPINN & 6 & 5.06 $\pm$ 0.17 & 4.91 $\pm$ 2.11 & 5.49 $\pm$ 1.92\\
\bottomrule
\end{tabular}
\caption{Qubit and depth scaling sweep on the hardware-matched $(a_1,a_2,\lambda)=(1,1,1)$ Helmholtz benchmark. Each cell reports the postprocessor gain (max local final-output) mean $\pm$ standard deviation across three seeds under the same 100-epoch L-BFGS matched protocol. TE consistently produces a lower gain than the fixed-angle repeat baseline across the qubit-count and ansatz-depth grid considered, confirming that the gain mechanism reported for the headline $4Q/3L$ configuration is not specific to that architecture.}
\label{tab:scaling-sweep}
\end{table*}

\subsection{Additional experiments}
\label{sec:additional}

\paragraph{Intermediate-frequency target.}
On the middle target, $(a_1,a_2)=(1,2)$, the same matched protocol gives a
trainable-embedding clean error of $0.25\pm0.20\%$ with gain $9.8\pm2.6$,
compared to $14.6\pm7.7\%$ with gain $124\pm17$ for the baseline. On the IBM
simulator, the errors are $61\pm10\%$ and $134\pm18\%$ respectively. A single
paired run on the real IonQ processor (seed 43) gave 46\% error with
correlation 0.90 for trainable embedding, and 122\% error with correlation 0.44
for the baseline. Since we chose this seed after seeing the simulator results,
this hardware pair should be read as an illustration and not as an independent
test. Table~\ref{tab:intermediate-frequency} has the numbers.

\paragraph{Other equations.}
We also tested two other equations, Poisson and Burgers, under the same
protocol. Again, trainable embedding gives lower gain and higher correlation
between simulator and hardware than the baseline (Table~\ref{tab:multipde}).
Our code does not have an exact solution for these two
equations, so we cannot report an error for them.

\begin{table*}[t]
\centering
\small
\begin{tabular}{lcc}
\toprule
Metric & TE-QPINN & Repeat QPINN\\
\midrule
Clean rel. $L_2$ (\%) & $0.252 \pm 0.201$ & $14.630 \pm 7.702$\\
Gain (max local) & $9.823 \pm 2.631$ & $124.249 \pm 17.420$\\
IBM fake sim: HW vs exact (\%) & $60.989 \pm 10.419$ & $133.520 \pm 18.076$\\
IBM fake sim: correlation & $0.810 \pm 0.117$ & $0.317 \pm 0.211$\\
IonQ QPU seed 43: HW vs exact (\%) & $46.105$ & $122.003$\\
IonQ QPU seed 43: correlation & $0.902$ & $0.444$\\
\bottomrule
\end{tabular}
\caption{Intermediate-frequency Helmholtz check with $(a_1,a_2,\lambda)=(1,2,1)$. Clean, gain, and IBM fake-backend entries are mean $\pm$ standard deviation over seeds 42, 43, 44. The IonQ QPU entries are paired single-seed seed-43 runs after the clean/simulator gate passed.}
\label{tab:intermediate-frequency}
\end{table*}

\begin{table}[t]
\centering
\small
\begin{tabular}{llrr}
\toprule
Equation & Model & Gain & Simulator-to-hardware correlation\\
\midrule
Poisson & Trainable embedding & $0.94 \pm 0.79$ & $0.75 \pm 0.31$\\
Poisson & Fixed-angle baseline & $7.80 \pm 7.44$ & $0.35 \pm 0.35$\\
Burgers & Trainable embedding & $7.13 \pm 2.43$ & $0.96 \pm 0.01$\\
Burgers & Fixed-angle baseline & $26.25 \pm 14.20$ & $0.54 \pm 0.23$\\
\bottomrule
\end{tabular}
\caption{Two other equations under the same matched protocol, three seeds,
IBM noise-model simulator. Error against the exact answer is not available
because our code has no exact solution for these equations.}
\label{tab:multipde}
\end{table}

\begin{figure}[t]
    \centering
    \includegraphics[width=0.7\linewidth]{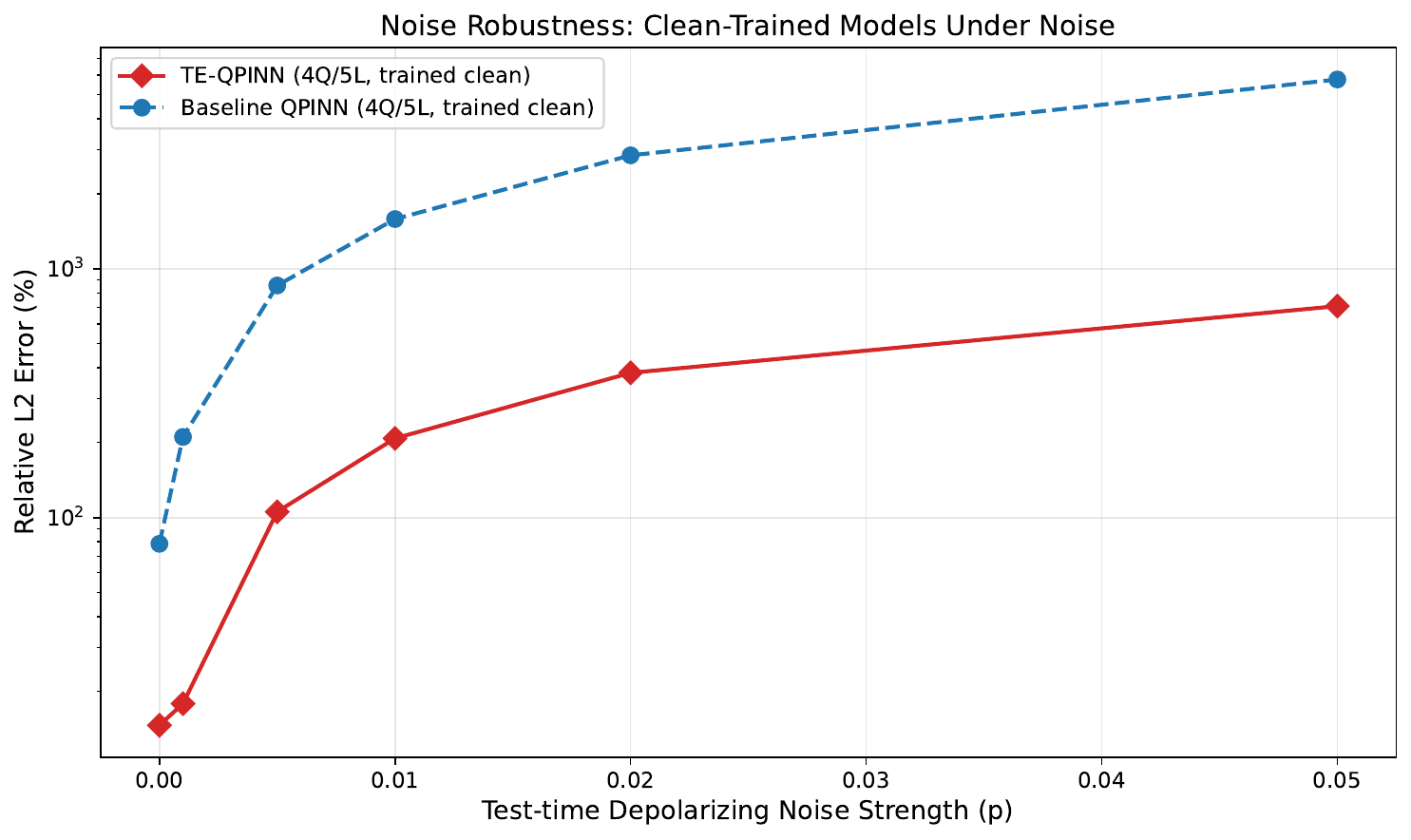}
    \caption{The first noise experiment, on the harder target, before any
    hardware was used. Depolarizing noise of increasing strength was added to
    a perfect simulator. The fixed-angle baseline passes 100\% error at a noise
    strength of 0.001, while the trainable-embedding model passes it at 0.005.}
    \label{fig:noise}
\end{figure}

\paragraph{Preliminary experiment with artificial noise.}
Before running on hardware, we added artificial depolarizing noise to the
simulator at strengths from 0.001 to 0.05 and evaluated the models trained on
the harder target (Figure~\ref{fig:noise}). The baseline's error went from 78\%
with no noise to 211\% at 0.001, while the trainable-embedding model's error
went from 14.6\% to 17.9\% at 0.001 and 106\% at 0.005. Once both errors are
past 100\%, the ratio between them is not meaningful since both models are
broken, so the fair summary is that the trainable-embedding model tolerated
about five times more noise before breaking. This was the evidence we used to
justify paying for hardware. It is not part of the main result, and it used a
different noise model from any of the backends in Figure~\ref{fig:gain}.

\paragraph{Hardware compute details.}
The IonQ results come from three matched 3-seed sweeps, one per encoding, plus
the single deployed checkpoints. Each 3-seed sweep is $3 \times 16 = 48$
separate jobs. A sweep took between 1.7 and 4.8 hours when the queue was
moving, and one sweep waited about 35 hours in the queue before its first
circuit ran. The IBM Marrakesh results use a single seed. Queue time, not shot
budget, was the main constraint on how many hardware evaluations this paper
contains.

\section{Limitations}
\label{sec:limits}

\paragraph{No quantum advantage claim.}
We do not show that quantum models beat classical ones. The classical network
is more accurate on every target by a wide margin, and we make no advantage
claim. This paper is about predicting which quantum models survive hardware,
not about whether they should be used.

\paragraph{The fit is retrospective.}
All 61 evaluations were collected before the line was fitted. This means we
have shown that the relation holds on data we already had, but not that it
predicted a result we had not seen yet. That prospective test is the obvious
next experiment, and we have not run it yet.

\paragraph{Checkpoint selection.}
The deployed model in Table~\ref{tab:headline-results} overfits, and its
checkpoint was selected using the exact answer, as explained in
Section~\ref{sec:curves}. The matched comparison does not have this flaw, and
the gain relation does not depend on it, but the headline numbers should be
read with this in mind.

\paragraph{Convergence.}
Not every run was trained to convergence. The equal-epoch comparison favors
the two encodings that converge faster. The 1000-epoch baseline is our answer
to this, but it is only one run.

\paragraph{Scope.}
The gain fit covers one equation family, circuits of at most 6 qubits, 16
evaluation points, and 3 seeds. The real IBM Marrakesh results use a single
seed. The gain is also defined with respect to our particular postprocessor, so
a differently shaped readout would change the numbers. We expect, but have not
shown, that the ordering of the models would stay the same.

\paragraph{Hardware spending rule.}
The rule we wrote in advance for deciding when to spend hardware budget, which
was committed before the re-uploading hardware runs, classified re-uploading as
not needing a hardware run. We later amended that rule, in a dated note, so
that the comparison table would have a hardware entry for all three encodings.
Both the original rule and the amendment are in the repository.

\section{Conclusion}
\label{sec:conclusion}

A hybrid quantum model can look excellent on a simulator and still fail on a real quantum computer, and the reason may not be in the quantum circuit at all but in the classical network that reads it out. If that readout is steep, the hardware’s small measurement errors are magnified in the final answer. The bound in Section~\ref{sec:bound} makes no use of the differential equation: it applies to any model whose quantum part is read out as estimated expectation values and processed by a differentiable classical network, which includes most hybrid classifiers, regressors, and quantum graph neural networks. We tested it on quantum PINNs, where the exact answer is known, and found that hardware error follows the gain as a power law across 61 evaluations on two noisy simulators and two real quantum computers based on different physics, while simulator accuracy does not track hardware performance. The constants 19 and 0.45 are specific to our setup and will change with the number of shots, the readout network, and the error measure; the trend, not the constants, is what should generalize. For classifiers, the gain should be compared with the decision margin, since noise causes a mistake only when it pushes an output across the decision threshold. The next step is to test the relation in two ways we have not yet done: by predicting hardware errors for new models before running them, rather than fitting results we already had, and by applying it to tasks other than solving differential equations, such as classification. Until then, our practical advice is the same for any hybrid model: before paying for quantum hardware, measure the gain.

\section*{Code and Data Availability}
Code for this analysis could be made available upon request.

\section*{Acknowledgments}
We thank the National Quantum Laboratory (QLab) at the University of Maryland and IBM Quantum for providing access to quantum computing resources.

\bibliographystyle{unsrtnat}
\bibliography{references}

\end{document}